\documentclass[aps,prl,reprint,groupedaddress]{revtex4-2}

\usepackage{amsmath}
\usepackage{physics}
\usepackage{graphicx}
\usepackage{xcolor}

\begin{document}

\title{
Using gauge freedom to remove spurious resonances in path-integral
simulations of vibrational spectra in condensed-phase systems
}

\author{J. Amira Geuther}
\affiliation{Institute for Molecular Physical Science, ETH Zurich, Switzerland}
\author{Jeremy O. Richardson}
\affiliation{Institute for Molecular Physical Science, ETH Zurich, Switzerland}

\date{\today}

\begin{abstract}
Ring-polymer molecular dynamics (RPMD) is a widely used method for modeling nuclear quantum effects in complex molecular systems. However, vibrational spectra computed with RPMD are frequently corrupted by unphysical peak splitting when ring-polymer normal modes come into resonance with physical vibrations. A partial solution has been offered by thermostatting the internal modes, which suppresses these splittings. However, it does so at the expense of broadening spectral lines. Here, we show that there is a gauge freedom in the path-integral dynamics that allows us to systematically shift the internal modes away from physical frequencies. This gauge RPMD formulation avoids spurious resonances without introducing artificial friction or line broadening. Operating without additional computational cost relative to standard RPMD, this approach provides a clean, accurate and efficient solution for calculating vibrational spectra in large condensed-phase systems.
\end{abstract}

\maketitle

Path integrals provide a formally exact framework for equilibrium thermodynamic properties of molecular quantum systems \cite{Feynman}.
These properties can be calculated efficiently by making use of the isomorphism of the quantum Boltzmann distribution and the classical statistical mechanics of a ring-polymer necklace of beads connected by springs \cite{Chandler+Wolynes1981,Parrinello1984Fcenter,Markland2018review}.
However, calculating real-time quantum dynamics %
in this way
remains computationally intractable for realistic systems, necessitating the development of approximate theories. 

The state-of-the-art method for approximating real-time quantum correlation functions in the path-integral formalism is ring-polymer molecular dynamics (RPMD) \cite{craigQuantumStatistics2004, habershonRingPolymerMolecular2013a}. The results are exact in the short-time limit \cite{braamsShorttimeLimit2006} and the dynamics conserve the quantum Boltzmann distribution while propagating the ring-polymer using classical equations of motion.
It has shown great success in calculating diffusion constants \cite{millerQuantumDiffusion2005a,millerQuantumDiffusion2005,suleimanovSurfaceDiffusion2012,calvoDiffusionHydrides2010,treninsNonMarkovianEffects2025}, reaction rates \cite{craigRefinedRing2005,suleimanovBimolecularReaction2011,RPInst,chenUltrafastBimolecular2026,bocusNuclearQuantum2023} and inelastic neutron scattering \cite{craigInelasticNeutron2006}.
In this way, it has driven the understanding of important physical processes such as electrofreezing and the manipulation of material properties \cite{stoccoElectricfieldDriven2025}, the structure and dynamics of interfaces \cite{litmanFullyFirstPrinciples2023}, and the molecular mechanisms of chemical reactions and charge transport \cite{gomezNeuralnetworkbasedMolecular2024, lanDynamicsCharge2024}.

One might expect a similar success for vibrational spectroscopy, but unfortunately, spurious resonances between the physical vibrational frequencies of the molecule and the ring-polymer normal modes can corrupt the spectrum by introducing artificial peak splittings \cite{Habershon2008spectra,wittApplicabilityCentroid2009,Rossi2014spectra,Ceriotti2016water,althorpePathIntegral2024}.
Overcoming this limitation of RPMD has been a central goal in the community over the past 20 years.
In particular, a partial solution has been found by artificially damping the internal ring-polymer modes \cite{rossiHowRemove2014}. However, this thermostatted ring-polymer molecular dynamics (TRPMD) has the disadvantage that while removing spurious resonances, it causes artificial line broadening \cite{rossiHowRemove2014}. Although much effort has been put towards designing a thermostat which reduces this side-effect \cite{rossiHowRemove2014,rossiFineTuning2017},
it is clear that the approach can never be fully satisfactory.

In recent years, the focus has thus shifted to centroid-based methods \cite{Voth1996AdvChemPhys, marxQuantumDynamics1999,paveseInitioCentroid1999, ohtaInitioCentroid2004,paesaniQuantitativeAssessment2010}, which unfortunately come with another problem of strongly red-shifted peaks at low temperatures \cite{wittApplicabilityCentroid2009}. This was partly alleviated with the development of quasi-centroid molecular dynamics (QCMD), which yields highly accurate spectra but requires the derivation of a specialized curvilinear coordinate system for each type of molecular system and is associated with an increased computational cost \cite{treninsPathintegralDynamics2019,lawrenceFastQuasiCentroid2023}. Another recently developed method, T$_\mathrm{e}$-PIGS, works around this problem but requires constructing a machine-learned centroid potential of mean force and relies on an assumption that this centroid potential can be well approximated at an elevated temperature \cite{musilQuantumDynamics2022}. 

In this work, we return to fix the original RPMD approach.
Instead of applying a thermostat to the dynamics, we exploit a symmetry of the path integral and choose 
a suitable gauge to systematically remove all spurious resonances by introducing a vector potential. The resulting `gauge RPMD' provides a powerful method for evaluating the real-time correlation function in path-integral simulations. However, unlike state-of-the-art centroid-based techniques, it does not require a complicated computational setup and can be directly implemented by introducing a single parameter in a standard RPMD simulation. 
In this way, it enables the accurate calculation of vibrational spectra using existing setups \cite{litmanIPI302024} to aid the understanding of physical phenomena in condensed phases.

In the following, we first present the RPMD Hamiltonian and explain how introducing a vector potential allows us to systematically control the frequencies of the artificial ring-polymer normal modes, avoiding spurious resonances with physical vibrational frequencies. 
We then demonstrate how this simple solution recovers the correct spectrum in a minimal model of an OH radical before applying it to a more realistic simulation of the vibrational spectrum of hexagonal ice.

The infrared vibrational spectrum can be computed as the Fourier transform of the real-time dipole--dipole Kubo-transformed correlation function $C_{\mu\mu}(t)$ as \cite{Zwanzig,Habershon2008spectra}
\begin{equation}
    I(\omega)\propto\int_{-\infty}^{\infty}\mathrm{e}^{-\mathrm{i}\omega t}\,C_{\mu\mu}(t)\,\dd t ,
\end{equation}
where $\mu$ is the dipole-moment operator and $\omega$ the frequency of the infrared light.
Within the RPMD formalism, this correlation function can be computed by propagating a ring-polymer necklace of $N$ instances of the system (called `beads') connected by springs. This maps a quantum particle onto a delocalized classical object evolving under a Hamiltonian given by \cite{craigQuantumStatistics2004}
\begin{equation}
    H(\mathbf{p},\mathbf{q})=\frac{||\mathbf{p}||^2}{2m}+\frac{mN^2}{2(\beta\hbar)^2}\sum_{k=1}^{N}(q_{k}-q_{k-1})^2+\sum_{k=1}^{N}V(q_k)
\end{equation}
with inverse temperature $\beta=1/k_\mathrm{B}T$, where $k_{\mathrm{B}}$ is the Boltzmann constant and $T$ the absolute temperature.
$q_k$ and $p_k$ are the positions and momenta of the $k^{\mathrm{th}}$ ring-polymer bead, which have cyclic boundary conditions such that $q_{N}\equiv q_0$, $V(q_k)$ is the potential at bead $k$, and $m$ is the mass of the system \footnote{Note that we simplify notation by working with a one-dimensional physical system but all equations trivially generalize to multidimensional systems by working in mass-weighted coordinates.}.
Fourier transforming the ring-polymer path allows it to be expressed in terms of its normal modes 
\begin{equation}
    Q_n = \sum_{k=1}^{N}T_{kn}q_k, \quad \text{where}\quad n=0,\pm1,\dots,\pm M,
\end{equation}
with $M=(N-1)/2$ for odd $N$, and
\begin{equation}
    T_{kn}=\begin{cases}
        \sqrt{1/N}\quad &n=0,\\
        \sqrt{2/N}\sin(2\pi kn/N)\quad &n=1,\dots,M,\\
        \sqrt{2/N}\cos(2\pi kn/N)\quad &n=-1,\dots,-M.
    \end{cases}
\end{equation}
The normal-mode momenta $P_n$ are defined analogously.
In terms of normal modes, the Hamiltonian is now given by 
\begin{equation}
    H(\mathbf{P}, \mathbf{Q}) =  \frac{||\mathbf{P}||^2}{2m} +\frac{m}{2}||\mathbf{\Omega}\mathbf{Q}||^2 + U(\mathbf{Q}) ,
\end{equation}
where $\mathbf{Q}=(Q_0,Q_1,Q_{-1},\dots,Q_M,Q_{-M})^\mathrm{T}$ contains the coordinates of the centroid of the path $Q_0$ and the $M$ pairs of internal modes. For instance, the first pair of normal modes $(Q_1,Q_{-1})$ describes the overall stretch of the path. The diagonal matrix $\mathbf{\Omega}$ encodes the internal frequencies of the ring-polymer, $\omega_n=\frac{2N}{\beta\hbar}\sin\left(\frac{|n|\pi}{N}\right)$. Additionally, the ring polymer experiences an external potential 
\begin{equation}
    U(\mathbf{Q})=\sum_{k=1}^{N}V\left(\sum_{n=-M}^{M}T_{kn}Q_n\right)
\end{equation}
expressed in terms of the normal-mode coordinates. 

It is these normal modes that can come into resonance with the vibrational frequencies of the system, resulting in unphysical energy leakage and spurious peak splitting.
The previous attempt to resolve this problem (TRPMD) added a stochastic thermostat to these modes, which resulted in spectral line broadening.

However, as we show in this work, instead of damping the dynamics, one can avoid the artificial resonances by making use of a symmetry in the ring-polymer Hamiltonian.
Just like in electrodynamics, one can introduce a vector potential $\mathbf{A}\mathbf{Q}$ to generate a new Hamiltonian 
\begin{equation}\label{eq:HA}
H_{\mathbf{A}}(\mathbf{P},\mathbf{Q}) = \frac{\vert\vert\mathbf{P}-\mathbf{A}\mathbf{Q}\vert\vert^2}{2m}  +\frac{m}{2}\vert\vert\mathbf{\Omega}\mathbf{Q}\vert\vert^2  + {U}(\mathbf{Q}) .
\end{equation}
Crucially, as the vector potential merely shifts the fictitious momenta, it does not affect the distribution of the path-integral bead positions that determine the quantum-mechanical distribution \cite{ceriottiEfficientFirstPrinciples2012}.
This provides a means of modifying the ring-polymer dynamics while preserving the true quantum Boltzmann distribution.
To avoid directly perturbing the centroid dynamics and to restrict the effect of the vector potential to the internal modes of the ring polymer, we choose $\mathbf{A}$ to act only on the degenerate mode pairs: 
\begin{equation}
\mathbf{A}=m\begin{pmatrix}
0 & 0 & 0 & 0 & 0 & \dots \\
0 & 0 & -\Gamma_1 & 0 & 0 & \dots \\
0 & \Gamma_1 & 0 & 0 & 0 & \dots \\
0 & 0 & 0 & 0 & -\Gamma_2 & \dots \\
0 & 0 & 0 & \Gamma_2 & 0 & \dots \\
\vdots & \vdots & \vdots & \vdots & \vdots & \ddots
\end{pmatrix} .
\end{equation}
This ensures that the desirable properties of RPMD are preserved, such as the correct high-temperature and harmonic limits as well as time-reversal symmetry of the correlation function \cite{craigQuantumStatistics2004, habershonRingPolymerMolecular2013a}.

There is one more property of ring polymers that we can use to determine appropriate values of $\Gamma_n$, and that is the invariance of imaginary time, $\tau$, around the path (equivalent to the cyclic permutational symmetry of the beads).
In the continuum limit, $N\to\infty$, %
the generator of imaginary-time translation is the angular momentum along the path
\begin{equation}
L=\frac{1}{2\pi}\int_0^{\beta\hbar} p(\tau)\frac {\dd q(\tau)}{\dd\tau}\,\dd\tau =\sum_{n=1}^M n \cdot \left(P_{-n}Q_n-P_nQ_{-n}\right) ,   
\end{equation}
which is equivalent to a simultaneous rotation of all degenerate normal-mode pairs scaled by their mode index $n$ \cite{althorpePathintegralApproximationsQuantum2021}.
In order to preserve imaginary-time translational symmetry,
we construct the vector potential such that $H_\mathbf{A}$ and $L$ commute under a Poisson bracket, which therefore requires
choosing $\Gamma_n=\Gamma\cdot n$, where $\Gamma$ is a global coupling parameter. %
Expanding the square in Eq.~\eqref{eq:HA} illuminates how the propagation under $H_{\mathbf{A}}$ factorizes into dynamics under a standard RPMD Hamiltonian with stiffened springs and a uniform rotation of the ring polymer along itself.
We note that gauge RPMD can alternatively be obtained from Matsubara dynamics in the same way as standard RPMD \cite{heleBoltzmannconservingClassicalDynamics2015,Hele2015RPMD,althorpePathintegralApproximationsQuantum2021}, with the symmetry stemming from the structure of the Matsubara phase.

In this way, the effect of the vector potential splits the previously degenerate frequency of each mode pair of the free ring polymer into a lower and upper branch, given by 
$\tilde{\omega}_{\pm n}=\sqrt{\omega_n^2+\Gamma_n^2}\pm\Gamma_n$. 
The gauge freedom thus allows us to modulate the internal-mode frequencies in order to systematically avoid spurious resonances with the physical degrees of freedom of the system.

Two limiting cases of the resulting dynamics are particularly instructive. While ordinary RPMD is recovered for $\Gamma=0$, in the opposite $\Gamma\to\infty$ limit, the lower-frequency branch tends to zero,
while the frequency of the upper branch adiabatically decouples and its amplitude vanishes. 
The internal motion of the ring polymer is therefore effectively frozen, such that it retains its initial shape as sampled from the quantum Boltzmann distribution. The simulation in this limit, which we term `rigid RPMD', thus becomes amusingly simple: all normal-mode propagators can be commented out. 
A comparison with centroid molecular dynamics (CMD), which dynamically evolves the centroid on a potential of mean force (PMF) generated by adiabatically separating the normal modes by artificially scaling the corresponding masses \cite{Hone2006CMD}, shows that these two are effectively opposing limits. While CMD allows the normal modes to equilibrate infinitely fast to give the instantaneous PMF at each location of the centroid, rigid RPMD freezes any normal-mode motion. 
In general, however, we will use a small finite value of $\Gamma$ such that the ring remains flexible.

In the following, we demonstrate numerically that choosing a suitable gauge eliminates the spurious resonances observed in standard RPMD calculations. First, we apply it to a 2D model of the OH radical given by
$V(\mathbf{r}) = \frac{1}{2} k (r - r_\mathrm{e})^2$,
where $r$ is the bond length and the parameters $k$ and $r_\mathrm{e}$ are chosen to match Refs.~\cite{wittApplicabilityCentroid2009,rossiHowRemove2014}.
We generate an initial equilibrium distribution of ring polymers with $N=32$ beads by Monte Carlo importance sampling. We then propagate the ensemble of ring-polymer trajectories in Cartesians by evolving the normal modes under the gauge Hamiltonian for 1000~fs with a time step of 0.25~fs using a symmetric-split integrator that updates the free ring polymer analytically in between two potential evaluations. Analogously to previous studies, we project out rotations using the scheme proposed by Witt et al.\ \cite{wittApplicabilityCentroid2009}. The resulting trajectories are then used to compute the dipole autocorrelation function, which is Fourier transformed to yield the dipole absorption cross section, $\sigma(\omega)\propto \beta\omega^2{I}(\omega)$. The dipole is calculated using the linear approximation $\bar{\boldsymbol{\mu}}(t) \propto \frac{1}{N}\sum_{k=1}^{N}\mathbf{r}_k(t)$. %

In this model, the  radial coordinate of the molecule is purely harmonic. It can, however, couple to the normal modes in the orthogonal direction.
Previous studies have demonstrated that the artificial resonances of RPMD result in a spurious peak splitting of the vibrational band of OH at several temperatures including 109\,K  \cite{wittApplicabilityCentroid2009,rossiHowRemove2014}, which we also analyze here.

\begin{figure}
\includegraphics[width=.8\linewidth]{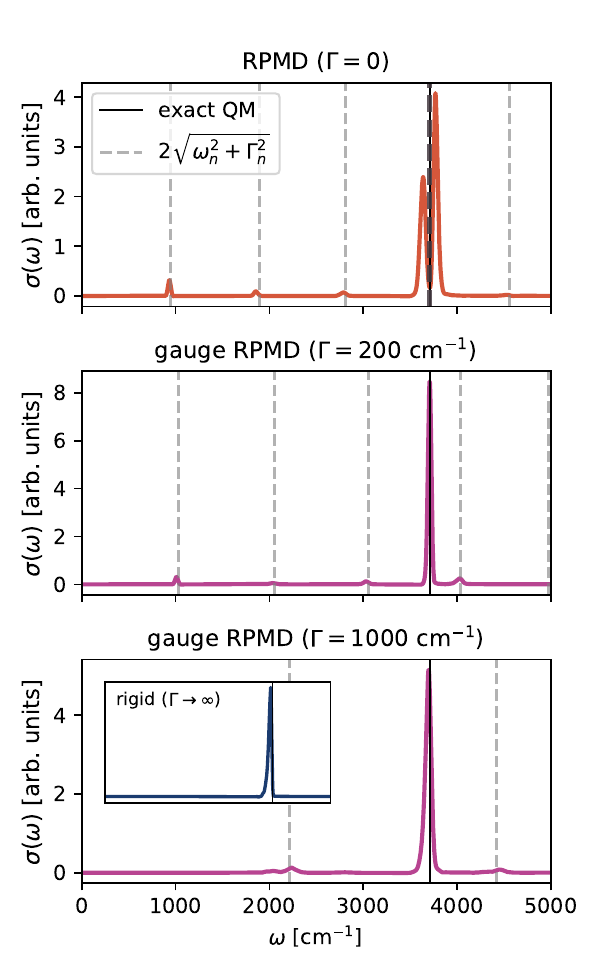}
    \caption{Calculated vibrational spectrum for a model of the OH radical. The topmost panel shows the results of a standard RPMD simulation with zero gauge. An overlap of the physical peak with $2\omega_4$ (indicated by the dashed, dark gray line) causes a spurious peak splitting. The second and third panel show that this can be avoided with a gauge shift of $\Gamma=200$ cm$^{-1}$ or $\Gamma=1000$ cm$^{-1}$. %
    These avoid the resonance seen in RPMD and obtain excellent agreement with the exact quantum-mechanical reference. However, as $\Gamma$ increases towards the rigid limit (inset), the spectral line shows a slightly broadened tail.}
    \label{fig:model}
\end{figure}

The precise origin of the resonances in this model was not fully understood before.
Following an analysis of nonlinear oscillations \cite{NonlinearOscillations},
we find that the leading-order coupling responsible for the resonance is quadratic in the normal-mode positions. %
Consequently, the internal modes predominantly drive the physical oscillator at twice their fundamental frequency, giving rise to resonances at $\Omega\approx 2\omega_n$, rather than $\Omega\approx\omega_n$ as was previously assumed \cite{wittApplicabilityCentroid2009,noteWittResonances}%
.
This is illustrated in the first panel of Fig.~\ref{fig:model} for standard RPMD, where the frequencies $2\omega_n$ are indicated by dashed lines.  Note that in more complex systems, additional resonance channels become important as well, such as combinations between different frequencies.

Introducing the vector potential splits the normal-mode frequencies into an upper and lower branch that recombine at quadratic order, resulting in the resonance condition $\Omega\approx\tilde{\omega}_{+n}+\tilde{\omega}_{-n}=2\sqrt{\omega_n^2+\Gamma_n^2}$. 
In this way, we can choose $\Gamma$ to shift the resonances away from the physical peaks,
and once the resonances are removed, the specific value of $\Gamma$ has very little effect on the simulated spectrum. %
To illustrate this, we have chosen to test two distinct values of $\Gamma$.
The second panel of Fig.~\ref{fig:model} shows an example of a small shift of $\Gamma=200$ cm$^{-1}$, which is sufficient to remove the resonance with the fourth ring-polymer normal mode. The peak maximum is in agreement with the quantum-mechanical reference within $7$~cm$^{-1}$ and the peak width is dominated by the resolution of the simulation. Likewise, a significantly larger shift can also be applied to completely change the structure of the normal modes relative to the physical frequency, as shown in the third panel for $\Gamma=1000$ cm$^{-1}$. This still agrees well with the reference within $19$ cm$^{-1}$ and is only slightly broadened.
We also consider the $\Gamma\rightarrow\infty$ limit.  The freezing of the propagation of the normal modes in rigid RPMD causes the ring polymer to be locked in its initial position, producing a slightly enlarged tail and a $42$~cm$^{-1}$ shift of the peak. However, even in this extreme case, this is no where near as pronounced as the artificial redshift of more than $1000$~cm$^{-1}$ observed in CMD \cite{wittApplicabilityCentroid2009,rossiHowRemove2014}.

Overall, these results clearly demonstrate how choosing a suitable gauge removes the spurious resonance problem of RPMD and recovers the quantum-mechanical reference frequency to a high accuracy with well resolved peaks. Importantly, apart from %
introducing one extra parameter,
the simulation setup of gauge RPMD is equivalent to standard RPMD\@.
In order to avoid the small errors introduced by rigid RPMD, we recommend choosing $\Gamma$ to be as small as possible, but just large enough to avoid the artificial resonances.

\begin{figure}
    \centering
    \includegraphics[width=\linewidth]{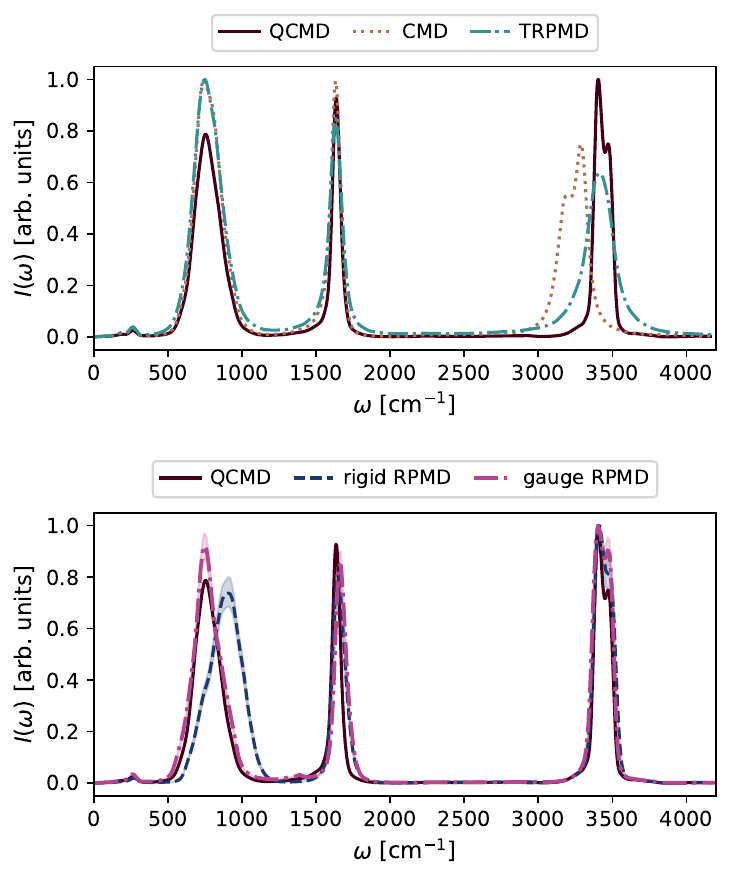}
    \caption{Infrared spectrum of ice at 150\,K obtained by QCMD, CMD, TRPMD and gauge RPMD simulations (with statistical error indicated by shaded regions). The high-frequency stretch peak differs significantly between CMD, TRPMD and QCMD\@. With respect to the benchmark QCMD calculations, CMD shows a red shift caused by the curvature problem. TRPMD cannot resolve the peak splitting as the damping of the normal modes broadens the spectrum. In contrast, gauge RPMD resolves the two separate peaks and its peak positions agree with QCMD\@. A rigid RPMD simulation further agrees with gauge RPMD and QCMD in the high-frequency region of the bend and stretching bands, although, the low-frequency peak associated with the libration is shifted in the rigid approximation, which is likely an effect of the failure of the rigid ring polymer to rearrange in regions with strong angular anisotropy and anharmonicity.
    }
    \label{fig:ice}
\end{figure}

Having demonstrated the success of gauge RPMD in this model system, we now apply it to hexagonal ice at 150\,K where it is known that RPMD suffers from spurious resonances \cite{Habershon2008spectra,rossiHowRemove2014,treninsPathintegralDynamics2019}. TRPMD alleviates this issue, but the line broadening caused by the thermostatting cannot resolve the split peak observed by reference QCMD or T$_{\mathrm{e}}$-PIGS calculations \cite{treninsPathintegralDynamics2019,lawrenceFastQuasiCentroid2023,musilQuantumDynamics2022}. Additionally, CMD spuriously redshifts the stretch peak \cite{treninsPathintegralDynamics2019}. These results are shown in the upper panel of Fig.~\ref{fig:ice}.
To compare with previous simulations, we choose a periodic cell of dimensions (25.6156, 29.5783, 27.8867)~bohr containing 96 water molecules, using the qTIP4P/F potential and dipole surfaces \cite{Habershon2009qtip4pf}. To equilibrate, 128 instances of the system were propagated for 20 ps using TRPMD with 64 beads and a Langevin thermostat \cite{Ceriotti2010PILE}. %
The gauge shift is applied to the momenta of the equilibrated samples, which are then propagated under the gauge RPMD Hamiltonian for a further 2.5 ps using a time step of 0.25~fs. To obtain the bead-averaged dipole autocorrelation functions, the trajectories were ensemble-averaged as well as time-averaged with windows of 800~fs. The final spectra were obtained by Fourier transforming and applying a Hann window of 750~fs.
To perform the gauge RPMD simulations, we divided the spectrum into two regions of interest: 0--1400~cm$^{-1}$ with $\Gamma=0$ and 1400--4000~cm$^{-1}$ with $\Gamma=4500$~cm$^{-1}$ to shift all the normal-mode frequencies away from the resonance with the O--H bend and stretch. 
The results are shown in Fig.~\ref{fig:ice}, where the statistical error of the calculation (estimated by bootstrapping) is illustrated by the shaded 95\% confidence intervals.
The positions and widths of the resulting gauge RPMD spectrum agree nearly perfectly with the more expensive QCMD calculations and, in particular, resolve the peak splitting of the high-frequency stretch mode at around 3500 cm$^{-1}$. These results demonstrate that RPMD can be used to compute accurate spectra by choosing an appropriate gauge. In particular, thermostatting, which would have caused artificial line broadening, is no longer needed to remove spurious resonances.

Lastly, we also performed rigid RPMD calculations resulting from taking the $\Gamma\to\infty$ limit. These agree nearly perfectly with the gauge RPMD and QCMD results in the high-frequency region but deviate in the libration band. This is caused by the failure of the rigid ring polymer to rearrange in regions with strong angular anisotropy and anharmonicity. This reinforces our proposal that the smallest possible gauge should be chosen for the simulation.

In conclusion, we have shown that there is a gauge freedom in the path integral that can be exploited in order to remove the so-called `spurious resonances' of ring-polymer molecular dynamics that plague simulations of vibrational spectroscopy. 
Previous efforts to eliminate these artifacts by damping the ring-polymer normal modes with a thermostat come at the unavoidable cost of artificial line broadening.
We show that this is not necessary in order to avoid these resonances. A more systematic solution is found by making use of the SO(2) symmetry of each ring-polymer mode pair 
to shift the internal frequencies away from the physical vibrations.
This is achieved by introducing a specially designed vector potential into the RPMD Hamiltonian. Importantly, all desired properties of RPMD, such as the conservation of the quantum Boltzmann distribution and imaginary-time translational invariance, are preserved by this transformation.

We demonstrate our new method in benchmark calculations for a model of the OH radical as well as for an atomistic simulation of hexagonal ice. 
In particular, the results of gauge RPMD are in close agreement with other state-of-the-art path-integral methods, such as QCMD and T$_{\mathrm{e}}$-PIGS, and do not suffer from the line broadening observed in TRPMD\@. However, while QCMD can so far only be applied to a small subset of problems (pure systems of small molecules with no bond breaking) as it requires the derivation of specialized curvilinear coordinates for each type of system, gauge RPMD is general. 
Importantly, it can be applied immediately in RPMD simulations, allowing a wide application to any problem to which RPMD can be applied. 
Moreover, it does not rely on the elevated-temperature assumption of T$_{\mathrm{e}}$-PIGS nor the construction of a machine-learned effective potential.
Overall, this places gauge RPMD as a clean, accurate and efficient solution for calculating vibrational spectra with path-integral simulations.

\begin{acknowledgments}
We thank George Trenins for supplying the QCMD, CMD and TRPMD results for ice.
J.A.G. thanks the Hans H. Günthard foundation for her doctoral fellowship.
\end{acknowledgments}

\bibliography{references,jeremyrefs}

\end{document}